\documentclass[12pt]{extarticle}
\pdfoutput=1
\usepackage{slashed}
\usepackage{latexsym}
\usepackage{amssymb}
\usepackage{amsmath}
\usepackage{diagbox}
\usepackage{autobreak}
\usepackage{graphicx}
\usepackage{arydshln}
\usepackage{adjustbox}
\usepackage{easybmat}
\usepackage{bbm}
\usepackage{cite}
\usepackage{bm}
\usepackage{booktabs}
\usepackage{rotating}
\usepackage{mathtools}
\usepackage{lscape}
\usepackage{hyperref}
\usepackage{color}
\usepackage{fancybox,framed}
\usepackage{multirow}
\usepackage{fancyhdr}
\usepackage{enumitem}
\usepackage{calrsfs}
\usepackage{tablefootnote}
\usepackage{cancel}
\usepackage[normalem]{ulem}
\usepackage[dvipsnames, svgnames, x11names]{xcolor}
\usepackage[most]{tcolorbox}
\usetikzlibrary{decorations.pathmorphing,decorations.markings,arrows.meta}

\definecolor{block-gray}{gray}{0.95}
\definecolor{shadecolor}{rgb}{0.01,0.199,0.1}

\newtcolorbox{codeSyntax}{enhanced, frame hidden, colback=block-gray, boxrule=0pt, borderline west={2pt}{0pt}{gray!80!black}}

\allowdisplaybreaks
\begin{document}
\thispagestyle{empty}
\begin{flushright}
  ANL--208506\\
  IRMP-CP3-26-43
\end{flushright}
\vspace{0.8cm}
\begin{center}
{\Large\sc Renormalization of the SMEFT to dimension\\[0.5cm] eight: Fermionic interactions III}
\vspace{0.8cm}

\textbf{Supratim Das Bakshi$^1$ and Zhe Ren$^2$}\\
\vspace{1.cm}
{\em {$^1$ HEP Division, Argonne National Laboratory, Argonne, Illinois 60439, USA}}\\
\vspace{0.3cm}
{\em {$^2$ Center for Cosmology, Particle Physics and Phenomenology (CP3), University of Louvain (UCLouvain),
Chemin du Cyclotron 2, B-1348 Louvain-la-Neuve, Belgium}}\\
\vspace{0.5cm}
\end{center}

\begin{abstract}
We compute the one-loop mixing of four-fermion operators into two-fermion operators in the dimension-eight Standard Model Effective Field Theory (SMEFT), for lepton- and baryon-number-conserving interactions.
Together with previous results~\cite{Bakshi:2024wzz,DasBakshi:2026pII}, this completes the one-loop running of the dimension-eight two-fermion operators induced by insertions of tree-level-generated operators.
The mixing obeys selection rules. In particular, vector $\psi^4\phi^2$ operators do not renormalize the dipole-like class $\psi^2X\phi^3$, while vector $\psi^4D^2$ operators contribute to this class only upon reduction to the physical basis.
We also compute the Higgs-mass-dependent contributions of dimension-eight operators to the running of the dimension-six two-fermion operators and of the Higgs quartic and Yukawa couplings.
We comment on the implications of these results for positivity bounds under running and for electroweak precision observables.
\end{abstract}

\newpage

\section{Introduction}
Effective field theory (EFT) is the natural language for interpreting precision measurements when new particles are too heavy to be produced directly.
If the new particles are much heavier than the electroweak scale, their low-energy effects are captured by the Standard Model effective field theory (SMEFT)~\cite{Buchmuller:1985jz,Grzadkowski:2010es,Brivio:2017vri,Isidori:2023pyp,Aebischer:2025qhh}, in which the Standard Model (SM) Lagrangian is supplemented by higher-dimensional operators built from the SM fields. Data from the Large Hadron Collider and from low-energy experiments now constrain a large part of the SMEFT parameter space; see e.g. Refs.~\cite{Ellis:2018gqa,Straub:2018kue,Aoude:2020dwv,Boughezal:2020uwq,Dawson:2020oco,Anisha:2020ggj,Anisha:2021hgc,Alasfar:2022zyr,deBlas:2022hdk,Allwicher:2022gkm,Kassabov:2023hbm,Bartocci:2023nvp,Boughezal:2022pmb,Celada:2024mcf,Hammou:2024xuj,Bartocci:2024fmm,terHoeve:2025gey,deBlas:2025xhe,deBlas:2025hbr} for recent analyses.

Because these measurements are made at very different energies, and the Wilson coefficients are fixed by the ultraviolet theory at a still higher scale, comparing them requires the renormalization group equations (RGEs) of the SMEFT.
At dimension six, the complete one-loop RGEs for the lepton- and baryon-number-conserving operators have been known for more than a decade~\cite{Jenkins:2013zja,Jenkins:2013wua,Alonso:2013hga}.
A series of partial two-loop computations~\cite{Panico:2018hal,Bern:2020ikv,EliasMiro:2021jgu,Jenkins:2023bls,DiNoi:2024ajj,Banik:2025wpi,DiNoi:2025arz,DiNoi:2025tka,Duhr:2025zqw,Duhr:2025yor,Chala:2025crd,Haisch:2025lvd,Haisch:2025vqj,Duhr:2026btw} has recently led to the complete two-loop RGEs~\cite{Born:2024mgz,Born:2026xkr}.
Comparable progress has been made for the low-energy EFT below the electroweak scale~\cite{Jenkins:2017jig}, at one~\cite{Jenkins:2017dyc} and two loops~\cite{Naterop:2024cfx,Naterop:2025lzc,Naterop:2025cwg}, and for general EFTs with arbitrary field content~\cite{Fonseca:2025zjb,Misiak:2025xzq,Aebischer:2025zxg,Aebischer:2025ddl,Fonseca:2025cls,Guedes:2025sax}.

The precision of current and future data makes the next order in the expansion, $\mathcal{O}(v^4/\Lambda^4)$, increasingly relevant~\cite{Degrande:2020evl,Dawson:2021xei,Dawson:2022cmu,Boughezal:2022nof,Heinrich:2022huh,Degrande:2023iob,Boughezal:2023nhe,Corbett:2023qtg,Ellis:2023zim,Celada:2024mcf,Assi:2024zap,deBlas:2025xhe}, and the one-loop RGEs at this order have been assembled piece by piece.
For the bosonic operators, both the contributions quadratic in dimension-six coefficients~\cite{Chala:2021pll} (see also Ref.~\cite{DasBakshi:2023htx}) and those linear in dimension-eight coefficients~\cite{DasBakshi:2022mwk} are available.
For the two-fermion operators, the quadratic dimension-six terms were obtained in Ref.~\cite{Bakshi:2024wzz} and the terms induced by bosonic and two-fermion dimension-eight operators in Ref.~\cite{DasBakshi:2026pII}.
Among the four-fermion operators, the running of the class $\psi^4D^2$ is known~\cite{Boughezal:2024zqa,Wu:2025qto}.
Earlier on-shell results can be found in Ref.~\cite{AccettulliHuber:2021uoa}, and further partial results in Refs.~\cite{Helset:2022pde,Assi:2023zid,Ardu:2022pzk,Asteriadis:2022ras,Liao:2024xel,Henriksson:2025vyi,Chala:2025crd,Assi:2025fsm,Ali:2026baw}.
These computations have also clarified structural properties of EFTs, such as the behavior of positivity bounds under running~\cite{Chala:2021wpj,Chala:2023jyx,Chala:2023xjy,Ye:2025zhs,Liao:2025npz}.

{Dimension-eight four-fermion operators arise naturally from
tree-level exchange of a heavy scalar or vector boson. If the leading
term in the propagator expansion generates a dimension-six
four-fermion operator, the next term in $q^2/M^2$ generates operators
of the class $\psi^4D^2$.
In Drell--Yan production, the interference of semileptonic
$\psi^4D^2$ operators with the SM can become more important
relative to the SM cross section at higher partonic energies. A complete analysis at $\mathcal{O}(v^4/\Lambda^4)$ includes
this interference alongside the squared dimension-six four-fermion
contributions~\cite{Boughezal:2021tih,Allwicher:2022gkm}.
Through one-loop mixing, dimension-eight four-fermion operators can
also induce corrections to Yukawa couplings, $Z$ and $W$ couplings
to fermions, and fermion dipole moments at
$\mathcal{O}(v^4/\Lambda^4)$, linking high-energy measurements to
precision observables.}

In this work we compute the last missing block in the one-loop renormalization of the dimension-eight two-fermion operators: the mixing of the four-fermion operators (classes $\psi^4\phi^2$, $\psi^4X$, $\psi^4\phi D$ and $\psi^4 D^2$ in the nomenclature of Ref.~\cite{Murphy:2020rsh}) into them.\footnote{ See also Ref.~\cite{Li:2020gnx} for another choice of dimension-eight SMEFT basis.} As in our previous works, we renormalize off shell, in the Green's basis of Ref.~\cite{DasBakshi:2026pII}, and reduce the result to the physical basis. The off-shell mixing pattern has a simple diagrammatic origin. Two
fermion fields from the four-fermion insertion enter the loop, while the other two supply the external fermions. All bosonic fields of the insertion are also external. This field content restricts the operator
classes that can mix off-shell (Sec.~\ref{sec:renormalization}). Beyond this leg counting, we find selection rules on the Lorentz structure of the four-fermion operators, which partly generalize to dimension eight the non-renormalization of dipole operators by vector four-fermion operators at dimension six~\cite{Alonso:2014rga,Elias-Miro:2014eia,Cheung:2015aba} (Sec.~\ref{sec:renormalization}).

Taken together with previous work~\cite{Chala:2021pll,DasBakshi:2022mwk,Bakshi:2024wzz,DasBakshi:2026pII}, our results complete the one-loop RGEs for all bosonic and two-fermion dimension-eight operators induced by tree-level generated operators in weakly coupled UV completions. What remains at dimension eight is the running of the four-fermion operators of the classes $\psi^4\phi^2$, $\psi^4X$ and $\psi^4\phi D$, for which only partial results are available~\cite{Liao:2024xel}; we leave it for future work.

In addition, we compute pieces left open in Ref.~\cite{DasBakshi:2026pII}: the contributions of the bosonic and two-fermion dimension-eight operators to the running of the dimension-six two-fermion operators, at $\mathcal{O}(\mu^2/\Lambda^2)$, and to the running of the Higgs quartic and Yukawa couplings, at $\mathcal{O}(\mu^4/\Lambda^4)$, where $\mu^2$ is the Higgs mass parameter. Four-fermion insertions contribute through the redundant two-fermion operators they generate. Of the four-fermion classes, only $\psi^4D^2$ contributes to the Yukawa running, and none
contributes to the running of the Higgs quartic
(Sec.~\ref{sec:dim6}).

{We obtain the RGEs for three fermion generations. Given their length, we quote only a few entries for illustration. The complete results are provided as \texttt{Mathematica} notebooks at \href{https://github.com/SMEFT-Dimension8-RGEs/Notebooks}{github.com/SMEFT-Dimension8-RGEs/Notebooks}, which also collects the results of Refs.~\cite{Chala:2021pll,DasBakshi:2022mwk,Bakshi:2024wzz,DasBakshi:2026pII}. The new results in this work are added to the two-fermion notebooks of Ref.~\cite{DasBakshi:2026pII}. The notebook \texttt{divergencies-\allowbreak{}two-\allowbreak{}fermionic-\allowbreak{}dim8linear.nb} contains the one-loop divergences in the Green's basis, including those with insertions of $\mu^2$; \texttt{redundancies-\allowbreak{}two-\allowbreak{}fermionic-\allowbreak{}dim8linear.nb} contains the on-shell relations that remove the redundant operators, including their terms proportional to $\mu^2$ and $\mu^4$; and \texttt{RGEs-\allowbreak{}two-\allowbreak{}fermionic-\allowbreak{}dim8linear.nb} contains the resulting RGEs in the physical basis. All relevant operators are defined in \texttt{basis.fr}.}

This article is organized as follows. Section~\ref{sec:conventions} introduces our conventions. Section~\ref{sec:renormalization} presents the calculation and the off-shell and on-shell mixing patterns. Section~\ref{sec:dim6} discusses the Higgs-mass-dependent contributions to the running of
dimension-six two-fermion operators and renormalizable couplings. We conclude in Section~\ref{sec:discussion} with the implications of our results for dipole moments, positivity bounds and electroweak precision observables.

\section{Conventions}\label{sec:conventions}
Following previous work~\cite{Chala:2021pll,DasBakshi:2022mwk,Bakshi:2024wzz,DasBakshi:2026pII}, we use the following form of the SM Lagrangian:
\begin{align}\nonumber
 \mathcal{L}_\text{SM} = & -\frac{1}{4}G_{\mu\nu}^{A}G^{A\,\mu\nu} -\frac{1}{4}W_{\mu\nu}^{I}W^{I\,\mu\nu} -\frac{1}{4}B_{\mu\nu}B^{\mu\nu}\\\nonumber
 &
+\overline{q} i \slashed{D}q
+\overline{l} i \slashed{D}l
+\overline{u} i \slashed{D}u
+\overline{d} i \slashed{D}d
+\overline{e} i \slashed{D}e
\\
& +\left(D_{\mu}\phi\right)^{\dagger}\left(D^{\mu}\phi\right)
+\mu^{2}|\phi|^{2}-\lambda|\phi|^{4}
-\left(
\overline{q} \widetilde{\phi} y^{u} u
+\overline{q}\phi y^{d} d
+\overline{l}\phi y^{e} e
+\text{h.c.}\right)~,
\end{align}
where $B$, $W$ and $G$ are the electroweak gauge bosons and the gluon, $l$ and $q$ ($e$, $u$ and $d$) are the left-handed (right-handed) leptons and quarks, and $\phi$ is the Higgs doublet. We use the minus-sign convention for the covariant derivative, with $g_1$, $g_2$ and $g_s$ the $U(1)_Y$, $SU(2)_L$ and $SU(3)_c$ gauge couplings. The lepton- and baryon-number-conserving SMEFT Lagrangian to dimension eight reads
\begin{equation}
    \mathcal{L}_\text{SMEFT} = \mathcal{L}_\text{SM} + \frac{1}{\Lambda^2}\sum_i c_i^{(6)}\mathcal{O}_i^{(6)}
    + \frac{1}{\Lambda^4}\sum_j c_{j}^{(8)}\mathcal{O}_j^{(8)}\,,
\end{equation}
where $\Lambda$ is the new-physics cutoff. We adopt $\epsilon^{0123}=+1$\footnote{Although most of the operators in our physical basis take the form of Ref.~\cite{Murphy:2020rsh}, our convention for the Levi-Civita tensor is opposite to the one used there, $\epsilon_{0123}=+1$ (see also Ref.~\cite{Chala:2021cgt}). The convention $\epsilon^{0123}=+1$ also holds for all results provided in the repository \href{https://github.com/SMEFT-Dimension8-RGEs/Notebooks}{github.com/SMEFT-Dimension8-RGEs/Notebooks}.} and $\widetilde\phi_j=\epsilon_{jk}\phi^{*k}$, and denote the coefficients of physical (redundant) operators by $c$ ($r$). We consider only operators that conserve baryon and lepton number: operators that violate them cannot mix into the baryon- and lepton-number-conserving two-fermion operators considered here at any order in the SM couplings, so the dimension-eight four-fermion operators with $\Delta B=\pm1$ (which also have $\Delta L=\pm1$) do not contribute to the anomalous dimensions computed here and are left out.

For the two-fermion operators, we use the physical and Green's bases of Ref.~\cite{DasBakshi:2026pII}, the former being a slightly modified version of Tables~4--9 of Ref.~\cite{Murphy:2020rsh}. The Green's basis extends the physical one by the classes $\psi^2D^5$, $\psi^2\phi D^4$ and $\psi^2XD^3$, which contain only redundant operators, and by redundant operators in the classes $\psi^2\phi^4D$, $\psi^2\phi^3D^2$, $\psi^2\phi^2D^3$, $\psi^2X\phi^2D$, $\psi^2X\phi D^2$ and $\psi^2X^2D$. For the four-fermion operators, we use a modified version of the baryon-number-conserving operators of Tables~10--18 of Ref.~\cite{Murphy:2020rsh}. Appendix~\ref{app:basis} details the differences between our physical basis and that of Ref.~\cite{Murphy:2020rsh} in both fermion sectors. We checked the completeness and linear independence of our physical basis with a
development version of \texttt{ABC4EFT}~\cite{Li:2022tec,ABC4EFT2:inprep}. This revealed a redundancy in the $e^4B$ sector of the basis of Ref.~\cite{Murphy:2020rsh}: in the conventions of that reference ($\epsilon_{0123}=+1$),
\begin{equation}
    Q^{(2)}_{e^4 B,prst} = -i\, Q^{(1)}_{e^4 B,ptsr}\,,
\end{equation}
so that, if no additional flavor symmetry or flavor relation is assumed, $Q^{(1)}_{e^4B}$ alone spans the $e^4B$ sector.\footnote{A similar redundancy occurs in the $\Delta B=1$ sector: $Q^{(4)}_{lq^3G}$ can be expressed as a linear combination of flavor permutations of $Q^{(1,2,3)}_{lq^3G}$.} Thus, we only include $Q^{(1)}_{e^4B}$ in our physical operator basis.

The two-fermion Wilson coefficients run as
\begin{equation}
    \dot{c}_i \equiv 16 \pi^2\tilde{\mu} \frac{d c_i^{(8)}}{d\tilde{\mu}} = \gamma^\prime_{ijk}c_j^{(6)} c_k^{(6)} + \gamma_{ij}c_{j}^{(8)}\,,
\end{equation}
where $\tilde\mu$ is the renormalization scale. The term $\gamma'$, which arises from pairs of tree-level generated~\cite{Craig:2019wmo} dimension-six operators, was obtained in Ref.~\cite{Bakshi:2024wzz}, and the contributions to $\gamma$ of the tree-level generated bosonic and two-fermion dimension-eight operators in Ref.~\cite{DasBakshi:2026pII}. Here we compute the contributions of the dimension-eight four-fermion operators to $\gamma$. 

\section{Renormalization}\label{sec:renormalization}
As in previous work~\cite{Chala:2021pll,DasBakshi:2022mwk,Bakshi:2024wzz,DasBakshi:2026pII}, we compute the divergences of the one-loop 1PI diagrams with a single four-fermion insertion in dimensional regularization, $D=4-2\epsilon$, and in the background-field method~\cite{Abbott:1980hw} with Feynman gauge for the quantum fields, project them onto the Green's basis of two-fermion operators, and reduce the result to the physical basis with the on-shell relations of Ref.~\cite{DasBakshi:2026pII}. Bosonic redundant operators are not renormalized by four-fermion insertions at one loop, so only two-fermion redundant operators enter the reduction.

The calculation was performed for three generations of fermions using a diagrammatic approach. The SM, in the background-field method, and the relevant effective operators are implemented in \texttt{FeynRules}~\cite{Alloul:2013bka}. The one-loop 1PI amplitudes are generated with \texttt{FeynArts}~\cite{Hahn:2000kx} and their UV divergences evaluated with \texttt{FeynCalc}~\cite{Shtabovenko:2025lxq}. The divergences are then matched onto the contact amplitudes of Green's-basis operators analytically. The Green's basis of bosonic and two-fermion operators, as well as its reduction to the physical basis, is already known from Refs.~\cite{Chala:2021cgt,Ren:2022tvi,DasBakshi:2026pII}. The reduction in Ref.~\cite{DasBakshi:2026pII} was performed with a
development version of \texttt{ABC4EFT}~\cite{Li:2022tec,ABC4EFT2:inprep}, keeping the full flavor structure, and cross-checked with \texttt{mosca}~\cite{LopezMiras:2025gar} in the one-generation limit. 

All our results were cross-checked in the physical basis and in the one-generation limit against an independent computation with a different code: the mixing of the four-fermion operators into the dimension-eight two-fermion operators, into the dimension-six two-fermion operators and into the Yukawa couplings, as well as the contributions of the bosonic and two-fermion operators to the dimension-six two-fermion operators and to $\lambda$, agree in all cases.

\begin{figure}[t]
    \centering
    \begin{tikzpicture}[line width=0.8pt, scale=0.9,
        fermion/.style={postaction={decorate},decoration={markings,mark=at position 0.55 with {\arrow{Stealth}}}},
        boson/.style={decorate,decoration={snake,amplitude=1.3pt,segment length=5pt}},
        scalar/.style={dashed}]
        \begin{scope}
            \coordinate (V) at (0,0);
            \draw[fermion] (-1.5,-0.9) -- (V);
            \draw[fermion] (V) -- (-1.5,0.9);
            \draw[fermion] (V) arc[start angle=180,end angle=0,radius=0.75];
            \draw[fermion] (1.5,0) arc[start angle=0,end angle=-180,radius=0.75];
            \draw[boson] (0.75,0.75) -- (0.75,1.5);
            \draw[boson] (0.75,-0.75) -- (0.75,-1.5);
            \fill (0.75,0.75) circle (1.6pt); \fill (0.75,-0.75) circle (1.6pt);
            \fill[gray] (V) +(-0.14,-0.14) rectangle +(0.14,0.14);
        \end{scope}
        \begin{scope}[xshift=5.2cm]
            \coordinate (V) at (0,0);
            \draw[fermion] (-1.6,-0.7) -- (V);
            \draw[fermion] (V) arc[start angle=-90,end angle=90,radius=0.75];
            \draw[fermion] (0,1.5) arc[start angle=90,end angle=270,radius=0.75];
            \draw[fermion] (V) -- (1.6,-0.7);
            \draw[scalar] (0.65,1.125) -- (1.26,1.475);
            \draw[scalar] (0,1.5) -- (0,2.2);
            \draw[scalar] (-0.65,1.125) -- (-1.26,1.475);
            \draw[scalar] (V) -- (-0.45,-1.35);
            \draw[scalar] (V) -- (0.45,-1.35);
            \fill (0.65,1.125) circle (1.6pt); \fill (0,1.5) circle (1.6pt); \fill (-0.65,1.125) circle (1.6pt);
            \fill[gray] (V) +(-0.14,-0.14) rectangle +(0.14,0.14);
        \end{scope}
        \begin{scope}[xshift=9.6cm]
            \coordinate (V) at (0,0);
            \draw[fermion] (-1.5,-0.9) -- (V);
            \draw[fermion] (V) -- (-1.5,0.9);
            \draw[fermion] (V) arc[start angle=180,end angle=0,radius=0.75];
            \draw[fermion] (1.5,0) arc[start angle=0,end angle=-180,radius=0.75];
            \draw[boson] (0.75,0.75) -- (0.75,1.5);
            \draw[scalar] (1.5,0) -- (2.2,0);
            \draw[boson] (V) -- (0,-1.4);
            \fill (0.75,0.75) circle (1.6pt); \fill (1.5,0) circle (1.6pt);
            \fill[gray] (V) +(-0.14,-0.14) rectangle +(0.14,0.14);
        \end{scope}
    \end{tikzpicture}
    \caption{Representative one-loop diagrams for the mixing of $\psi^4D^2$ into $\psi^2X^2D$ (left), $\psi^4\phi^2$ into $\psi^2\phi^5$ (center) and $\psi^4X$ into $\psi^2X^2\phi$ (right). The gray square denotes the four-fermion operator and black dots SM couplings; dashed and wavy lines are Higgs and gauge bosons.}
    \label{fig:topologies}
\end{figure}
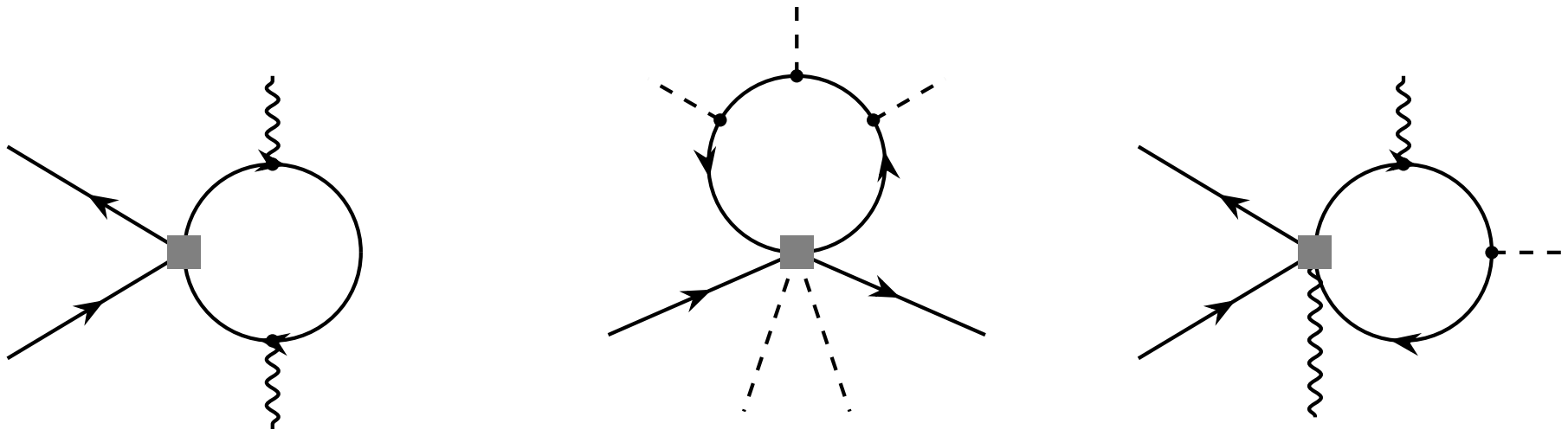

\paragraph{Structure of the mixing.} At one loop, two of the four fermion fields of the inserted operator are contracted into a single fermion line that closes the loop, while all its other fields are external. The two fields can belong to the same bilinear, giving a closed fermion loop, or to different bilinears, giving a fermion line through both; representative diagrams are shown in Fig.~\ref{fig:topologies}. Hence: (i) a four-fermion operator only renormalizes two-fermion operators built from its own fermions; (ii) $\psi^4\phi^2$ ($\psi^4\phi D$) operators only renormalize classes with at least two (one) Higgs fields, and $\psi^4X$ operators only renormalize classes with a field strength; (iii) every term of an entry has a total degree in the couplings $(g,y)$, counting $\lambda$ twice, equal to the number of bosonic fields of the two-fermion operator minus that of the four-fermion one. The resulting patterns, which are the same for lepton and quark operators, are shown in Tab.~\ref{tab:ADMred}. All entries of our results obey these rules. Beyond them, the class $\psi^2D^5$ is not renormalized by any four-fermion operator, although diagrams exist for every $\psi^4D^2$ insertion, and the class $\psi^2XD^3$ is renormalized only by $\psi^4D^2$ operators.

\paragraph{Selection rules.} In the physical basis, the $\psi^4\phi^2$ operators renormalize only $\psi^2\phi^5$, $\psi^2\phi^4D$ and $\psi^2X\phi^3$, and, among the four-fermion operators, only the $\psi^4D^2$ ones renormalize $\psi^2\phi^2D^3$, $\psi^2X\phi D^2$ and $\psi^2X^2D$. Both statements follow from the length theorem of Ref.~\cite{Bern:2019wie}, which forbids mixing
into operators with fewer fields in the physical basis. The corresponding entries of the Green's basis do not vanish, but they involve only redundant operators, whose field-redefinition shifts cancel in the physical coefficients. 

Mixing from $\psi^4\phi^2$ into the dipole-like class $\psi^2X\phi^3$ is further restricted by the helicity-weight theorem~\cite{Cheung:2015aba} (see also Refs.~\cite{Craig:2019wmo,Bresciani:2026yuw,Craig:2026oga}), which constrains the anomalous dimensions in the physical basis since it follows from the unitarity cuts of on-shell amplitudes. The $\psi^4\phi^2$ operators with two left- and two right-handed Weyl fermions, i.e.\ the vector and the $(\bar LR)(\bar RL)$ ones, have holomorphic weights $(w,\bar w)=(6,6)$, while the operators of $\psi^2X\phi^3$ have $(w,\bar w)=(4,8)$ or $(8,4)$, so that the theorem forbids this mixing up to contributions that require non-holomorphic products of Yukawa couplings. We find that these contributions vanish as well: only the $(\bar LR)(\bar LR)$ operators of the class $\psi^4\phi^2$, with $(w,\bar w)=(8,4)$ or $(4,8)$, renormalize $\psi^2X\phi^3$. The same zero holds in the Green's basis, although the theorem, being an on-shell statement, does not require it there. Hence, like the vector four-fermion operators at dimension six~\cite{Alonso:2014rga,Elias-Miro:2014eia,Cheung:2015aba}, the vector $\psi^4\phi^2$ operators do not renormalize the dipole-like operators at one loop.

Two zeros are not explained by these theorems, but can be understood by examining the relevant
helicity and angular-momentum channels. First, in the physical basis, the $\psi^4\phi D$ operators do not renormalize $\psi^2X^2\phi$.
On the two-particle cut, the fermion pair must produce the two gauge bosons, whose helicities are equal in the target operator. The required massless SM tree amplitude, $A(\psi\bar\psi X^\pm X^\pm)$, vanishes, as discussed at dimension-six in Ref.~\cite{Cheung:2015aba}. Second, in both bases, the scalar $(\bar LR)(\bar LR)$ operators with different fermions in the two bilinears, such as $(\bar l e)\epsilon(\bar q u)(\phi^\dagger\phi)$, do not renormalize $\psi^2X\phi^3$. For this example, the on-shell zero has the same
origin as the absence of one-loop mixing of $\mathcal O^{(1)}_{lequ}$ into dimension-six dipoles~\cite{Jenkins:2013wua,Alonso:2013hga}.
The scalar bilinear creates a fermion pair with $j=0$, whereas the dipole selects $j=1$~\cite{Jiang:2020rwz}.

The vector $\psi^4D^2$ operators, with $(w,\bar w)=(4,4)$, are not protected by the helicity-weight theorem. In the Green's basis they do not contribute to $\psi^2X\phi^3$, but this zero is lifted by the field redefinitions. For instance, in the one-generation limit $\mathcal{O}_{e^4D^2}$ renormalizes four redundant operators whose field-redefinition shifts~\cite{DasBakshi:2026pII} contain $c_{leB\phi^3}$,
\begin{equation}\label{eq:onshellleB}
    c_{leB\phi^3}\to c_{leB\phi^3} + \frac{g_1^2y^e}{8}\,r^{(8)}_{e^2BD^3} - \frac{y^e}{2}\,r^{(7)}_{e^2B\phi^2D} + \frac{g_1y^e}{8}\Big(r^{(14)}_{e^2\phi^2D^3} - r^{(16)}_{e^2\phi^2D^3}\Big) + \ldots\,,
\end{equation}
where the dots stand for redundant operators that are not renormalized by $\mathcal{O}_{e^4D^2}$. With
\begin{equation}
    \dot r^{(8)}_{e^2BD^3}=\frac{4}{3}\,g_1\,c_{e^4D^2}\,,\quad
    \dot r^{(7)}_{e^2B\phi^2D}=4\,g_1|y^e|^2\,c_{e^4D^2}\,,\quad
    \dot r^{(14,16)}_{e^2\phi^2D^3}=-\frac{4}{3}\,|y^e|^2\,c_{e^4D^2}\,,
\end{equation}
the two $\psi^2\phi^2D^3$ contributions cancel and
\begin{equation}
    \dot c_{leB\phi^3} \supset \frac{1}{6}\,g_1y^e\big(g_1^2-12\,|y^e|^2\big)\,c_{e^4D^2}\,.
\end{equation}

\begin{table}[tbp]
    \centering
    \renewcommand{\arraystretch}{1.3}
    \setlength{\tabcolsep}{4pt}
    \begin{tabular}{|c||*{4}{>{\centering\arraybackslash}p{1.05cm}|}|*{4}{>{\centering\arraybackslash}p{1.05cm}|}}
            \hline
            & \multicolumn{4}{c||}{Green's basis (off shell)} & \multicolumn{4}{c|}{physical basis (on shell)} \\
            \hline
            & $\psi^4 \phi^2$ & $\psi^4 X$ & $\psi^4 \phi D$ & $\psi^4 D^2$ & $\psi^4 \phi^2$ & $\psi^4 X$ & $\psi^4 \phi D$ & $\psi^4 D^2$ \\
            \hline\hline
            $\psi^2\phi^5$ & $\checkmark$ & $\smallsetminus$ & $\checkmark$ & $\checkmark$ & $\checkmark$ & 0 & $\checkmark$ & $\checkmark$ \\ \hline
            $\psi^2\phi^4 D$ & $\checkmark$ & $\smallsetminus$ & $\checkmark$ & $\checkmark$ & $\checkmark$ & 0 & $\checkmark$ & $\checkmark$ \\ \hline
            $\psi^2 X\phi^3$ & $\checkmark^{\,\dagger}$ & $\checkmark$ & $\checkmark$ & $\checkmark^{\,\dagger}$ & $\checkmark^{\,\dagger}$ & $\checkmark$ & $\checkmark$ & $\checkmark$ \\ \hline
            $\psi^2\phi^3 D^2$ & $\checkmark$ & $\smallsetminus$ & $\checkmark$ & $\checkmark$ & 0 & 0 & $\checkmark$ & $\checkmark$ \\ \hline
            $\psi^2 X\phi^2 D$ & $\checkmark$ & $\checkmark$ & $\checkmark$ & $\checkmark$ & 0 & $\checkmark$ & $\checkmark$ & $\checkmark$ \\ \hline
            $\psi^2\phi^2 D^3$ & 0 & $\smallsetminus$ & $\checkmark$ & $\checkmark$ & 0 & 0 & 0 & $\checkmark$ \\ \hline
            $\psi^2 X^2\phi$ & $\smallsetminus$ & $\checkmark$ & $\checkmark$ & $\checkmark$ & 0 & $\checkmark$ & 0 & $\checkmark$ \\ \hline
            $\psi^2 X\phi D^2$ & $\smallsetminus$ & $\checkmark$ & $\checkmark$ & $\checkmark$ & 0 & 0 & 0 & $\checkmark$ \\ \hline
            \textcolor{gray}{$\psi^2\phi D^4$} & $\smallsetminus$ & $\smallsetminus$ & 0 & $\checkmark$ & -- & -- & -- & -- \\ \hline
            $\psi^2 X^2 D$ & $\smallsetminus$ & $\checkmark$ & $\smallsetminus$ & $\checkmark$ & 0 & 0 & 0 & $\checkmark$ \\ \hline
            \textcolor{gray}{$\psi^2 X D^3$} & $\smallsetminus$ & 0 & $\smallsetminus$ & $\checkmark$ & -- & -- & -- & -- \\ \hline
            \textcolor{gray}{$\psi^2 D^5$} & $\smallsetminus$ & $\smallsetminus$ & $\smallsetminus$ & 0 & -- & -- & -- & -- \\ \hline
    \end{tabular}
    \caption{Structure of the mixing of four-fermion into two-fermion operators: mixing of the four-fermion classes (in columns) into the two-fermion classes (in rows), off shell in the Green's basis (left) and on shell in the physical basis (right), for the lepton and the quark two-fermion operators alike. Classes in \textcolor{gray}{gray} are entirely redundant and absent from the physical basis (--). $\smallsetminus$: no diagram contributes at one loop (leg counting, see text); 0 in the Green's basis: there are diagrams, but their combination vanishes; 0 in the physical basis: the physical coefficients vanish, either because no Green's-basis coefficient that feeds them is renormalized or because only redundant operators are renormalized and their field-redefinition shifts cancel; \checkmark: non-vanishing; $\checkmark^{\,\dagger}$: non-vanishing only through some of the non-Hermitian (scalar and tensor) operators of the class, zero for every vector operator.}
    \label{tab:ADMred}\label{tab:ADMphy}
\end{table}

\section{Contributions proportional to the Higgs mass}\label{sec:dim6}
Dimension-eight operators also renormalize dimension-six operators and the renormalizable couplings, with anomalous dimensions proportional to powers of the only dimensionful parameter of the renormalizable Lagrangian, the Higgs mass term $\mu^2$:
\begin{equation}\label{eq:dim6rge}
    \dot{c}_i^{(6)} \supset \frac{\mu^2}{\Lambda^2}\,\gamma^{\prime\prime}_{ij}\,c_{j}^{(8)}\,,\qquad
    \dot{\lambda} \supset \frac{\mu^4}{\Lambda^4}\,\gamma^{\lambda}_{j}\,c_{j}^{(8)}\,,\qquad
    \dot{y}^{\psi} \supset \frac{\mu^4}{\Lambda^4}\,\gamma^{y^\psi}_{j}\,c_{j}^{(8)}\,.
\end{equation}
Since the dimension-six operators enter the Lagrangian with a factor
of $1/\Lambda^2$, all three terms in Eq.~\eqref{eq:dim6rge}
contribute at order $1/\Lambda^4$ in the EFT expansion. We compute them for the two-fermion operators of the Warsaw basis~\cite{Grzadkowski:2010es} (classes $\psi^2\phi^3$, $\psi^2X\phi$ and $\psi^2\phi^2D$), for $\lambda$ and for the Yukawa couplings.\footnote{The Higgs mass parameter is not renormalized by fermionic operators: at order $\mu^6/\Lambda^4$ it receives contributions only from the bosonic class $\phi^4D^4$. These were obtained in Ref.~\cite{DasBakshi:2022mwk}, and our calculation reproduces them.} The corresponding corrections to the dimension-six four-fermion operators are left for future work. As in Ref.~\cite{DasBakshi:2026pII}, the sources are the dimension-eight operators that can be generated at tree level in weakly coupled ultraviolet completions~\cite{Craig:2019wmo}: all four-fermion operators and the classes $\psi^2\phi^5$, $\psi^2\phi^4D$, $\psi^2X\phi^3$, $\psi^2\phi^3D^2$, $\psi^2X\phi^2D$, $\psi^2\phi^2D^3$, $\phi^4D^4$, $\phi^6D^2$, $X^2\phi^4$ and $X\phi^4D^2$. The remaining classes, $\psi^2X\phi D^2$, $\psi^2X^2\phi$, $\psi^2X^2D$, $X^2\phi^2D^2$, $X^3\phi^2$ and $X^4$, are generated only at one loop, so that their contributions are effectively of two-loop order; $\phi^8$ does not contribute at one loop.

There are three types of contributions:
\begin{enumerate}[label=(\roman*),leftmargin=*,itemsep=2pt]
    \item One-loop diagrams with insertions of $\mu^2$ on internal Higgs lines, which we compute off shell in the dimension-six Green's basis of Ref.~\cite{Gherardi:2020det} and reduce on-shell. For the bosonic sources, the 1PI functions with two external fermions have no divergence at this order. These operators contribute only through the redundant bosonic dimension-six operators that they generate, which are removed by the equations of motion of the gauge and Higgs fields.
    \item The terms proportional to $\mu^2$ in the on-shell relations that remove the redundant dimension-eight operators,
    \begin{equation}
        c_i^{(6)}\to c_i^{(6)}+\frac{\mu^2}{\Lambda^2}\,b_{ik}\,r_k^{(8)}\,,
    \end{equation}
    together with the analogous shifts of $\lambda$ and $y^\psi$ at order $\mu^4$. We obtain them by requiring that the on-shell tree-level amplitudes of each redundant operator, computed in the unbroken phase with a massive Higgs doublet, are reproduced by physical operators of dimension eight and lower. As a by-product, this provides an independent test of the massless relations of Ref.~\cite{DasBakshi:2026pII} for all the redundant lepton operators and for the redundant quark operators generated by the sources above, with agreement in all cases.
    \item The corrections of order $\mu^4$ to the Higgs and fermion kinetic terms induced by tadpoles of the $\phi^4D^4$ and $\psi^2\phi^2D^3$ operators, which enter the running of $\lambda$ and $y^\psi$ through field renormalization.
\end{enumerate}
The four-fermion operators contribute only through (ii): the one-loop diagrams with a four-fermion insertion and two external fermions contain no Higgs propagator.
The Higgs mass parameter itself is renormalized at order $\mu^6/\Lambda^4$ only by the $\phi^4D^4$ operators.
Operators containing fermions do not contribute: their fermion fields must be closed into a loop, which at one loop contains no Higgs propagator and hence no dependence on $\mu^2$.

The resulting pattern is shown in Tab.~\ref{tab:dim6}.
The operators without derivatives, $\psi^2\phi^5$ and $\psi^2X\phi^3$, contribute only through (i), via the diagram in which two Higgs fields of the operator are closed into a loop; their entries are therefore independent of the SM couplings.
A few entries read, in the one-generation limit,
\begin{align}
    \dot{c}_{e\phi} &\supset \frac{\mu^2}{\Lambda^2}\left[-16\, c_{le\phi^5} + y^e \left(-6\, c_{\phi^6D^2}^{(1)} + 4\, c_{\phi^6D^2}^{(2)}\right)\right]\,, \qquad
    \dot{c}_{eB} \supset -6\,\frac{\mu^2}{\Lambda^2}\, c_{leB\phi^3}\,, \\*
    \dot{c}_{\phi e} &\supset \frac{\mu^2}{\Lambda^2}\left[-6\, c_{e^2\phi^4D} + g_1^2\left(- c_{\phi^4D^4}^{(1)} + \frac{3}{2}\, c_{\phi^4D^4}^{(2)} - \frac{1}{2}\, c_{\phi^4D^4}^{(3)}\right)\right]\, .
\end{align}
The terms with $c_{\psi^2\phi^5}$, $c_{\psi^2\phi^4D}$ and $c_{\phi^6D^2}$ agree with those of Ref.~\cite{Assi:2025fsm}, upon using $\mu^2=\lambda v^2$ and the relation between the bases; to the best of our knowledge, the remaining ones are new.

\begin{table}[tbp]
    \centering
    \renewcommand{\arraystretch}{1.4}
    \setlength{\tabcolsep}{2.5pt}
    \newcommand{\stk}[1]{\begin{tabular}[c]{@{}c@{}}#1\end{tabular}}
    \newcommand{\rot}[1]{\rotatebox{90}{\,#1\,}}
    \newcolumntype{C}[1]{>{\centering\arraybackslash}p{#1}}
    \begin{tabular}{|c||C{0.74cm}|C{0.74cm}|C{1.35cm}||C{0.74cm}|C{0.74cm}|C{0.74cm}|C{1.12cm}|C{0.74cm}|C{1.35cm}||C{0.74cm}|C{0.74cm}|C{0.74cm}|C{1.12cm}|}
        \hline
        & \multicolumn{3}{c||}{bosonic} & \multicolumn{6}{c||}{two-fermion} & \multicolumn{4}{c|}{four-fermion} \\
        \hline
        & \rot{$\phi^6 D^2$} & \rot{$X\phi^4 D^2$} & \rot{$\phi^4 D^4$}
        & \rot{$\psi^2\phi^5$} & \rot{$\psi^2\phi^4 D$} & \rot{$\psi^2 X\phi^3$} & \rot{$\psi^2\phi^3 D^2$} & \rot{$\psi^2 X\phi^2 D$} & \rot{$\psi^2\phi^2 D^3$}
        & \rot{$\psi^4\phi^2$} & \rot{$\psi^4 X$} & \rot{$\psi^4\phi D$} & \rot{$\psi^4 D^2$} \\
        \hline\hline
        $\psi^2\phi^3$   & $y$ & $g\,y$ & $g^2y,\lambda y$ & $1$ & $y$ & 0 & \stk{$g^2,\lambda,$\\$y^2$} & $g\,y$ & \stk{$g^2y,\lambda y,$\\$y^3$} & $y$ & 0 & $y^2$ & $\lambda y,y^3$ \\
        \hline
        $\psi^2 X\phi$   & 0 & 0 & 0 & 0 & 0 & $1$ & $g$ & $y$ & $g\,y$ & 0 & $y$ & 0 & $g\,y$ \\
        \hline
        $\psi^2\phi^2 D$ & 0 & $g$ & $g^2$ & 0 & $1$ & 0 & $y$ & $g$ & $g^2,y^2$ & 0 & 0 & $y$ & $y^2$ \\
        \hline\hline
        $\lambda$        & $1$ & $g$ & $g^2,\lambda$ & 0 & 0 & 0 & $y$ & 0 & $y^2$ & 0 & 0 & 0 & 0 \\
        \hline
        $y$              & 0 & 0 & $y$ & 0 & 0 & 0 & $1$ & 0 & $y$ & 0 & 0 & 0 & $y$ \\
        \hline
    \end{tabular}
    \caption{Structure of the Higgs-mass corrections in Eq.~\eqref{eq:dim6rge}: mixing of the dimension-eight classes (in columns) into the dimension-six two-fermion classes at order $\mu^2$ and into the Higgs quartic and Yukawa couplings at order $\mu^4$ (in rows). The class $X^2\phi^4$, which does not contribute, is not shown. The four-fermion operators contribute only through the redundant two-fermion operators that they generate. Non-vanishing entries show the powers of the gauge ($g$), Yukawa ($y$) and Higgs quartic ($\lambda$) couplings that appear; $0$ stands for a vanishing entry.}
    \label{tab:dim6}
\end{table}

\section{Discussion}\label{sec:discussion}
We have computed the complete one-loop mixing of dimension-eight four-fermion operators into dimension-eight two-fermion operators in
the baryon- and lepton-number-conserving SMEFT. Together with previous results, this completes
the one-loop RGEs for the bosonic and two-fermion dimension-eight Wilson coefficients for tree-level generated operators in weakly coupled UV completions. The complete results, including the Higgs-mass-dependent contributions, are provided as \texttt{Mathematica} notebooks at \href{https://github.com/SMEFT-Dimension8-RGEs/Notebooks}{github.com/\allowbreak SMEFT-Dimension8-RGEs/\allowbreak Notebooks}. What remains at this order is the running of the four-fermion operators of the classes $\psi^4\phi^2$, $\psi^4X$ and $\psi^4\phi D$ (that of the $\psi^4D^2$ class is known~\cite{Wu:2025qto}) and the $\mu^2$ corrections to the dimension-six four-fermion operators. We conclude with three implications of our results.
\begin{enumerate}
    \item \emph{Dipole moments.} Vector $\psi^4\phi^2$ operators renormalize neither the dimension-eight dipole-like operators nor, at order $\mu^2$, the dimension-six dipoles (Tab.~\ref{tab:dim6}), so they induce no logarithmically enhanced contributions of $\mathcal{O}(v^4/\Lambda^4)$ to lepton and quark dipole moments through one-loop running. This is not the case for the vector $\psi^4D^2$ operators, through the field redefinitions, Eq.~\eqref{eq:onshellleB}, nor for the vector $\psi^4X$ operators, which contribute directly with three powers of the Yukawa couplings.
       \item \emph{Positivity.} Our results fulfill the constraints implied by positivity~\cite{Chala:2023jyx,Chala:2023xjy}. The $\psi^4D^2$, $\psi^2X^2D$ and $\psi^2\phi^2D^3$ operators are constrained by positivity bounds from forward elastic scattering~\cite{Remmen:2019cyz,Remmen:2020vts,Chala:2023xjy}, and in a basis in which these bounds read $\tilde c\geq0$, the anomalous dimensions mixing bounded coefficients must be non-positive~\cite{Chala:2023jyx,Chala:2023xjy}. For example, for the $\psi^4D^2$ operators renormalizing $e^2\phi^2D^3$ and $e^2B^2D$ we find, in the one-flavor limit,
    \begin{align}
        -\dot c^{(1)}_{e^2\phi^2D^3}-\dot c^{(2)}_{e^2\phi^2D^3} &= 2|y^e|^2\big(c_{e^4D^2}+c^{(2)}_{l^2e^2D^2}\big) + 6|y^u|^2\big(c^{(2)}_{q^2e^2D^2}+c^{(2)}_{e^2u^2D^2}\big) \nonumber\\*
        &\quad + 6|y^d|^2\big(c^{(2)}_{q^2e^2D^2}+c^{(2)}_{e^2d^2D^2}\big)\,,\label{eq:pos1}\\*
        -\dot c_{e^2B^2D} &= \frac{4}{9}\,g_1^2\Big(6\,c_{e^4D^2}+3\,c^{(2)}_{l^2e^2D^2}+c^{(2)}_{q^2e^2D^2}+8\,c^{(2)}_{e^2u^2D^2}+2\,c^{(2)}_{e^2d^2D^2}\Big)\,.\label{eq:pos2}
    \end{align}
    The coefficients $c^{(1)}_{f^2f'^2D^2}$ of $D^\nu(\bar f\gamma^\mu f)\,D_\nu(\bar f'\gamma_\mu f')$ with $f\neq f'$, which are not bounded by positivity, do not appear. Using rotations $\vec c_O=R_O\cdot\vec{\tilde c}_O$ in which the bounds read $\tilde c\geq0$,\footnote{Specifically: $\tilde c^{(1)}_{e^2\phi^2D^3}=-c^{(1)}_{e^2\phi^2D^3}-c^{(2)}_{e^2\phi^2D^3}$, $\tilde c_{e^2B^2D}=-c_{e^2B^2D}$, $\tilde c_{e^4D^2}=-c_{e^4D^2}$, and $\tilde c^{(1)}_{f^2f'^2D^2}=-c^{(2)}_{f^2f'^2D^2}$, $\tilde c^{(2)}_{f^2f'^2D^2}=c^{(1)}_{f^2f'^2D^2}$, the latter not bounded. Since the unbounded directions do not contribute, the result does not depend on the remaining freedom in $R_O$.} we obtain
    \begin{align}
        \dot{\tilde c}^{(1)}_{e^2\phi^2D^3} &= -2|y^e|^2\big(\tilde c_{e^4D^2}+\tilde c^{(1)}_{l^2e^2D^2}\big) - 6|y^u|^2\big(\tilde c^{(1)}_{q^2e^2D^2}+\tilde c^{(1)}_{e^2u^2D^2}\big) \nonumber \\
        &\quad \, - 6|y^d|^2\big(\tilde c^{(1)}_{q^2e^2D^2}+\tilde c^{(1)}_{e^2d^2D^2}\big)\,,\\
        \dot{\tilde c}_{e^2B^2D} &= -\frac{4}{9}\,g_1^2\Big(6\,\tilde c_{e^4D^2}+3\,\tilde c^{(1)}_{l^2e^2D^2}+\tilde c^{(1)}_{q^2e^2D^2}+8\,\tilde c^{(1)}_{e^2u^2D^2}+2\,\tilde c^{(1)}_{e^2d^2D^2}\Big)\,.
    \end{align}
    All anomalous dimensions in this basis are non-positive. For $e^4D^2$, $e^2u^2D^2$ and $e^2d^2D^2$ this agrees with the signs obtained in Ref.~\cite{Chala:2023xjy} solely from unitarity and analyticity of the S-matrix, while for $l^2e^2D^2$ and $q^2e^2D^2$ no sign is predicted there. More generally, in the one-flavor limit our results reproduce all the zeros and definite signs that Ref.~\cite{Chala:2023xjy} predicts for the mixing of four-fermion into two-fermion operators.
    \item \emph{Electroweak precision observables.} Among the dimension-eight two-fermion classes, the vector $\psi^4\phi^2$ operators, probed at high transverse momentum through their four-fermion contact interactions, renormalize only $\psi^2\phi^5$ and $\psi^2\phi^4D$, i.e.\ the dimension-eight corrections to the Yukawa couplings and to the $Z$ and $W$ couplings to fermions. For instance, for the coupling of the $Z$ boson to right-handed leptons we find, in the one-generation limit,
    \begin{align}
        \dot c_{e^2\phi^4D} \supset\; & -\frac{8}{3}\big(g_1^2-3|y^e|^2\big)c_{e^4\phi^2} - \frac{2}{3}\big(g_1^2+3|y^e|^2\big)c^{(1)}_{l^2e^2\phi^2} + \frac{2}{3}\big(g_2^2-3|y^e|^2\big)c^{(2)}_{l^2e^2\phi^2} \nonumber\\
        & + \frac{2}{3}\big(g_1^2+9|y^u|^2-9|y^d|^2\big)c^{(1)}_{q^2e^2\phi^2} + 2\big(g_2^2-3|y^u|^2-3|y^d|^2\big)c^{(2)}_{q^2e^2\phi^2} \nonumber\\
        & + \frac{2}{3}\big(2g_1^2-9|y^u|^2\big)c_{e^2u^2\phi^2} - \frac{2}{3}\big(g_1^2-9|y^d|^2\big)c_{e^2d^2\phi^2}\,.
    \end{align}
To illustrate the effect of a lepton--top contact interaction,
consider the contribution
\begin{equation}
    \dot c_{e^2\phi^4D,pr}
    \supset -6\,c_{e^2u^2\phi^2,prst}\,
    (y^{u\dagger}y^u)_{ts}\,.
\end{equation}
In the up-quark mass basis, suppose that
$c_{e^2u^2\phi^2,pr33}$ is the only source at the matching scale
and that $c_{e^2\phi^4D,pr}(\Lambda)=0$. Including the hypercharge
term, the leading-logarithmic result is
\begin{equation}
    c_{e^2\phi^4D,pr}(m_Z)
    \simeq
    \frac{6|y_t|^2-\tfrac43 g_1^2}{16\pi^2}
    \ln\!\frac{\Lambda}{m_Z}\,
    c_{e^2u^2\phi^2,pr33}(\Lambda)\,.
\end{equation}
For $\Lambda=3$~TeV, the prefactor is approximately $0.1$.
A lepton--top contact interaction at the matching scale thus
induces a correction to the $Z$ coupling to right-handed charged
leptons at order $v^4/\Lambda^4$.
\end{enumerate}

\section*{Acknowledgments}
We are grateful to Mikael Chala for his warm encouragement and valuable comments on the manuscript.
ZR is supported by the Fonds de la Recherche Scientifique -- FNRS through the I.I.S.N.\ convention 4.4517.08 ``Theory of fundamental interactions''. SDB is supported by the U.S.~Department of Energy under contract DE-AC02-06CH11357. We gratefully acknowledge the computing resources provided by the Laboratory Computing Resource Center at Argonne National Laboratory.

\appendix

\section{Comparison with Murphy's Basis}\label{app:basis}

\begin{enumerate}
\item \emph{Hermitian conjugates.} Operators marked ``$+\,$h.c.'' in Ref.~\cite{Murphy:2020rsh} enter as
$c\,\mathcal{O}+c^*\mathcal{O}^\dagger$, so that in the one-generation limit the coefficients of Hermitian
operators are real and those of the ``$+\,$h.c.'' operators complex. In the class $\psi^2\phi^2D^3$, where
Murphy lists $Q^{(1,2)}$ without ``$+\,$h.c.'', we use $\mathcal{O}+\mathcal{O}^\dagger$; since
$Q^\dagger_{pr}=Q_{rp}$ up to integration by parts and equations of motion, both choices span the same space,
and $c_{\rm Murphy}=2c$ for a Hermitian $c$.

\item \emph{Factors of $i$.} The 62 two-fermion operators built from $\bar\psi\gamma^\mu\overleftrightarrow{D}^\nu\psi$
(22 in the class $\psi^2X^2D$) or from $\phi^\dagger\overleftrightarrow{D}_\mu\phi$ and
$\phi^\dagger\overleftrightarrow{D}{}^I_\mu\phi$ (40 in the class $\psi^2X\phi^2D$) are printed without a factor
$i$ and are then anti-Hermitian. We include the $i$, $\mathcal{O}=\pm i\,Q_{\rm Murphy}$, so that these operators
are Hermitian and their coefficients real.

\item \emph{Vanishing operators.} $Q^{(1,2)}_{udW\phi^2D}$ vanish as printed, because
$\widetilde\phi^\dagger\overleftrightarrow{D}{}^I_\mu\phi=0$. We use the only non-vanishing structure,
$\widetilde\phi^\dagger\tau^ID_\mu\phi$.

\item \emph{Normalization.} In $\mathcal{O}_{ud\phi^4D}$, $\mathcal{O}^{(1,2)}_{udG\phi^2D}$ and
$\mathcal{O}^{(1,2)}_{udB\phi^2D}$ we write $\widetilde\phi^\dagger D_\mu\phi$ instead of
$\widetilde\phi^\dagger\overleftrightarrow{D}_\mu\phi=2\,\widetilde\phi^\dagger D_\mu\phi$, so that
$c_{\rm Murphy}=c/2$. Symmetrized derivatives are written as $D_\mu D_\nu+D_\nu D_\mu$, without a factor $1/2$.

\item \emph{Basis elements in $\psi^2X^2D$.} For the mixed types ($\psi^2GWD$, $\psi^2GBD$, $\psi^2WBD$) and the operators with one dual field strength, we choose the operators to be monomials. They are connected to Murphy's basis by linear transformations.

\item \emph{Order of field-strength indices.} In $Q^{(3)}_{q^2udB}$ and $Q^{(3)}_{lequB}$ the two Lorentz indices
of $B$ are printed on top of each other, $B_\mu^{\,\nu}$, so that their order is not fixed by the table. We read the
lower index first,
\begin{equation}
\mathcal{O}^{(3)}_{lequB}=(\bar l^j_p\sigma^{\mu\rho}e_r)\,\epsilon_{jk}\,(\bar q^k_s\sigma_\rho{}^{\nu}u_t)\,B_{\mu\nu}\,,
\end{equation}
and likewise for $\mathcal{O}^{(3)}_{q^2udB}$. The opposite reading, $B^{\nu}_{\mu} \Rightarrow B_{\nu\mu}$, flips the sign
of these two Wilson coefficients and of their contributions to the anomalous dimensions.

\item \emph{Dual field strengths.} We use $\epsilon^{0123}=+1$, whereas Ref.~\cite{Murphy:2020rsh} uses $\epsilon_{0123}=+1$. The coefficients of the operators with one dual field strength therefore have the opposite sign to those of Ref.~\cite{Murphy:2020rsh}.

\item \emph{Redundant operators.} We do not include the redundant operator $Q^{(2)}_{e^4B}$ (see Sec.~\ref{sec:conventions}).

\item \emph{Misprints.} $\mathcal{O}^{(6)}_{leq^2\phi D}=i(\bar q_p\gamma^\mu\tau^Iq_r)\,[(\bar l_sD_\mu e_t)\,\tau^I\phi]$
is written with $\gamma^\mu$ (the table has $\gamma^\nu$), and the bilinears of the class $\psi^2\phi^4D$ carry the
bars that are missing in the table.
\end{enumerate}
Apart from these points, the operators used here coincide with those of Ref.~\cite{Murphy:2020rsh}. Further corrections to Murphy's basis, needed to make operators gauge invariant, non-vanishing or
non-degenerate, concern only baryon-number-violating four-fermion operators; they are listed in the file \texttt{basis.fr} at
\href{https://github.com/SMEFT-Dimension8-RGEs/Notebooks}{github.com/SMEFT-Dimension8-RGEs/Notebooks}.

\bibliographystyle{style}
\bibliography{refs}

\end{document}